\documentclass[sigplan,nonacm]{acmart}
\usepackage{booktabs,array,xcolor,xspace,pifont,algorithm}
\usepackage[noend]{algpseudocode}
\algrenewcommand{\algorithmiccomment}[1]{\hfill\textcolor{black!55}{$\triangleright$ #1}}
\newcommand{\sys}{WattVisor\xspace}
\setcopyright{none}
\makeatletter
\@ifpackageloaded{hyperxmp}{\let\hyxmp@parse@acmart\relax}{}
\makeatother
\begin{document}
\title[WattVisor]{WattVisor: Stop Paying for Your Neighbor's Watts on Shared GPUs}
\author{Jiayi Wang}
\affiliation{\institution{University of Washington}\city{Seattle}\state{Washington}\country{USA}}
\email{jwang710@uw.edu}
\author{Jingqun Zhang}
\affiliation{\institution{University of Washington}\city{Seattle}\state{Washington}\country{USA}}
\email{jq86@uw.edu}
\author{Ang Li}
\affiliation{\institution{University of Washington}\city{Seattle}\state{Washington}\country{USA}}
\email{angliz@uw.edu}

\begin{abstract}
Datacenter GPUs increasingly operate under power caps as chip power demand grows, datacenters oversubscribe provisioned power, and server platforms constrain power delivery and cooling.
Under a cap, what a workload gets is set by power more than by the
compute it owns. Meanwhile, the GPU is increasingly shared among AI
serving and other workloads to improve its utilization. On contemporary NVIDIA GPUs, Multi-Instance GPU (MIG) partitions have dedicated compute and memory resources but share a device-wide power cap and Streaming Multiprocessor (SM) clock. When one tenant drives the GPU to the cap, the shared DVFS governor throttles all partitions, potentially causing a latency-critical neighbor to miss its latency target.

We propose \textbf{\sys}, a power management architecture that makes power an explicitly managed per-tenant resource on shared GPUs. \sys combines per-partition power metering with independent per-GPC dynamic voltage-frequency control. Its power arbiter uses per-tenant budgets, priorities, and phase declarations to select operating points before each phase begins, updates them from partition energy counters at sub-millisecond intervals, and lends unused budget in priority order. 
On an open-source serving simulator with a power model calibrated
on the H100 and B200, \sys restores a prioritized interactive tenant's time-to-first-token (TTFT) to near its same-cap standalone value ($1.00$-$1.07\times$) across all evaluated H100 and B200 caps, compared with measured slowdowns of up to $1.35\times$ and $2.18\times$, respectively. These results show that \sys brings
power on a spatially shared GPU under explicit per-tenant control.
\end{abstract}

\maketitle

\section{Introduction}
\label{sec:intro}

\begin{figure}[t]
\centering
\includegraphics[width=0.96\columnwidth]{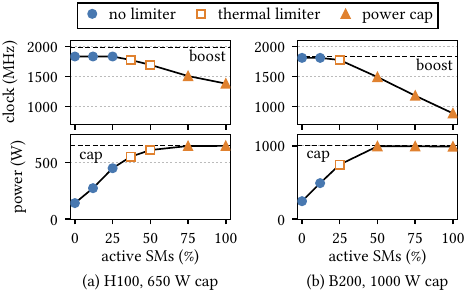}
\caption{A uniform-fill GEMM confined to a fraction of the SMs, on the
H100 at 650\,W and the B200 at 1000\,W: settled SM clock (top) and
board power (bottom).
Markers indicate whether the power-cap limiter, the thermal
limiter, or neither is active at each point.}
\Description{Two columns of two panels: SM clock and board power
against the percentage of SMs running a GEMM, for the H100 at 650 W
and the B200 at 1000 W, with markers showing whether no limiter, the
thermal limiter, or the power cap was active.}
\label{fig:darksilicon}
\end{figure}

Power increasingly bounds the performance that a datacenter GPU can
deliver, for three reasons. The first is
dark silicon: a modern GPU
cannot always sustain
its boost clock across all of its SMs under its configured
board-power limit.
Boost is therefore opportunistic: a firmware DVFS governor steers
frequency and voltage toward a board-power
target~\cite{gtx680-whitepaper}, causing power-dense compute-bound
kernels to settle below rated boost. On our H100, a GEMM using more than a quarter of the SMs no longer
sustains the boost clock at our system's configured 650\,W limit,
and one that fills the die settles at 1381\,MHz versus a 1980\,MHz
boost. On a B200 at
its default 1000\,W limit,
the same GEMM settles at 887\,MHz versus 1830\,MHz
(Figure~\ref{fig:darksilicon}). The second is oversubscription: a datacenter provisions less power
than the sum of its GPUs'
thermal design power (TDP) ratings
and caps the servers when they peak
together~\cite{thunderbolt-osdi20,dynamo-isca16}; an Azure study
estimates that LLM inference clusters could host 30\% more servers
under the same budget~\cite{polca-asplos24}, and a supercomputing
center has deployed a 60\% GPU power cap across its
cluster~\cite{supercloud-capping-socc23}. The third is the form factor: a GPU's
sustainable board-power limit depends on the module's power
delivery and cooling, not only on the die,
so the H100 ships at 700\,W as an SXM module but at 350\,W as a PCIe
card and 400\,W as
NVL~\cite{h100-whitepaper,nvidia-h100-pcie-pb,nvidia-h100-nvl-pb},
and Blackwell systems ship at 1000\,W as the HGX B200 and 700\,W as
the HGX B100~\cite{lenovo-hgx-b200,semianalysis-blackwell}.
These shipping configurations illustrate the range of power
limits that deployments must support.
Under a power limit, the watts a workload may draw, more than the SMs it owns, determine its throughput and latency.

At the same time, GPUs are increasingly shared.
Each generation packs more compute into one device than many services
can use, so operators co-locate tenants to raise
utilization~\cite{miso-socc22,lithos-sosp25},
with one important use case pairing
latency-critical serving with best-effort batch or training
work~\cite{reef-osdi22,flexllm,lithos-sosp25}. On NVIDIA GPUs, there are three common sharing mechanisms: by default,
tenants time-slice the whole GPU in turns; MPS (Multi-Process Service)
runs their kernels concurrently, with optional SM resource
provisioning~\cite{nvidia-mps}; MIG (Multi-Instance GPU) partitions
the GPU into hardware-iso\-lated instances~\cite{nvidia-mig}.
Latency-critical serving favors
spatial sharing, running concurrently
under MPS or MIG~\cite{miso-socc22,routerwise,c2cserve}, since under
time-slicing
a short request arriving while another tenant is running must wait for the current time slice to end
~\cite{nvidia-mps,lithos-sosp25}.

Under MIG, each tenant owns its own slice of the hardware. However, on
contemporary GPUs the power cap and the SM clock are shared
device-wide, and the cap is enforced by device-wide DVFS control that
reduces the SM clock seen by every partition:
an embedded controller samples board power and steers clock frequency
and voltage toward the target~\cite{gtx680-whitepaper,peres-ospert13},
using aggregate board power rather than per-tenant
measurements~\cite{schieffer-mig-power,mig-power-partition}. A latency-critical tenant thus cannot hold its latency target once a neighbor draws the
GPU to its cap. Figure~\ref{fig:motivation} shows
this effect on real hardware for an LLM serving pair, a Qwen2.5-1.5B interactive
tenant in one MIG instance and a Qwen2.5-7B batch tenant in the other,
both served by vLLM (setup in \S\ref{sec:eval:workloads})
. When co-located, the
interactive tenant's median time-to-first-token (TTFT) rises to
$1.35\times$ its value when running alone at the same cap on an H100
at 300\,W and $2.18\times$ on a B200 at 400\,W.
On the H100 at 300\,W, the pair's combined draw reduces the shared SM clock from 1980 to 1250\,MHz. The batch tenant's time per token is also 6\% higher than when it runs alone at the same cap.
We argue that \textbf{on a shared GPU, who slows down when the power
cap hits should be explicitly controllable in software, not a side
effect of one clock.}

To address this issue, we propose \textbf{\sys}, a multi-tenant power
management architecture that makes power a per-tenant resource on a
MIG-partitioned GPU. \sys adds
per-partition power metering and independent voltage-frequency
control,
so that software decides which partitions give up watts when the cap
is hit. Together with the measurements that motivate it, this paper
makes the following contributions:

\begin{figure}[t]
\centering
\includegraphics[width=\columnwidth]{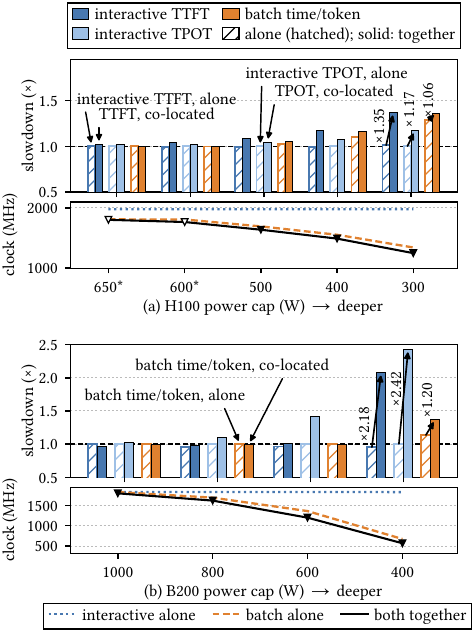}
\caption{An interactive tenant and a batch tenant on one GPU split
into
two equal-sized three-slice MIG instances,
on (a)~an H100 and (b)~a B200: a 1\,req/s Qwen2.5-1.5B interactive
tenant on one instance and a prefill-heavy Qwen2.5-7B batch tenant on
the other, both served by vLLM
(\S\ref{sec:eval:workloads}), alone (hatched bars) and together
(solid bars).
Bar heights are normalized to each tenant running alone at the default cap. TTFT (time to first token); TPOT (time per output token).
Starred caps indicate that the thermal limiter is also active.}
\Description{Grouped bars of slowdown versus power cap for an
interactive and a batch tenant on H100 and on B200, alone and
co-located, with the shared SM clock plotted beneath each.}
\label{fig:motivation}
\end{figure}

\begin{enumerate}

\item \textbf{We characterize and quantify power-induced
interference} between MIG partitions under a power cap, on an H100
and a B200 (Figure~\ref{fig:motivation}).

\item \textbf{We identify the limitations and need of current power interface} (\S\ref{sec:background} and
\S\ref{sec:design:telemetry}, Figures~\ref{fig:step}
and~\ref{fig:operand}): its telemetry is device-wide and
per-partition power cannot be reliably inferred from ordinary clock and activity counters alone due to data-dependent power.
The governor is also too slow for power tuning with millisecond-scale workload phase changes.

\item \textbf{We design \sys} (\S\ref{sec:design}), a multi-tenant
power management architecture that enables software to control power
allocation among MIG partitions under a shared device power cap.
\sys combines power sensing for GPCs and memory slices with independent
per-GPC voltage-frequency domains. Its arbiter uses feed-forward and
closed-loop control to allocate power according to software-set
per-tenant reservations and priorities, while lending unused budgets
to other tenants.

\item \textbf{We evaluate \sys in calibrated simulation}
(\S\ref{sec:eval}--\S\ref{sec:results}) on
Vidur~\cite{vidur-mlsys24}, an open-source LLM serving simulator
extended with a power model calibrated on the H100 and B200.
\sys holds the interactive tenant of Figure~\ref{fig:motivation} at $1.00\times$ its same-cap alone TTFT at every H100 cap and down to 600\,W on the B200, and at $1.07\times$ at 400\,W.
On the H100 at 300\,W, protecting the interactive tenant
reduces batch throughput by 29\% relative to the batch tenant running
alone at the same cap.  We further show the arbiter's response to wrong phase declarations and cap changes tick by tick, and that latency protection holds under pessimistic assumptions about regulator efficiency, the static-power split, and clock slew, at a cost in batch throughput. Against request rate limiting and a smaller partition measured on the H100, \sys keeps more batch throughput at any interactive latency.

\end{enumerate}

\section{Background on GPU Power Interface }
\label{sec:background}
\label{sec:background:bg}
\label{sec:background:gaps}
\label{sec:background:motivation}
\label{sec:char:fast}
\label{sec:char:loop}

Software sets a GPU's power cap through the vendor's management
stack: NVML and \texttt{nvidia-smi} on NVIDIA GPUs, and ROCm SMI
on AMD GPUs. The cap lies within a vendor-defined range
(200--700\,W on our H100). A controller in the power-management
unit regulates average board power by adjusting the SM clock
and voltage along the voltage-frequency
curve~\cite{peres-ospert13,gtx680-whitepaper,frontier-powercap-sc25}.
The interface reports board power, the SM clock, and
throttle-reason bits. Privileged software can also lock the
device-wide clock and, on supported GPUs, select predefined
power profiles~\cite{nvidia-wpps,nvidia-wpp-arxiv}.
This interface has two limitations for shared GPUs.

First, power management is device-wide. Under MPS or MIG
sharing, the interface provides no
per-partition power meter, power budget, or clock
control~\cite{nvidia-mig,schieffer-mig-power,mig-power-partition}.
Both power-cap and thermal limiting reduce the same device-wide
SM clock~\cite{nvidia-smi-manual,peres-ospert13}. Consequently,
a clock reduction triggered by one tenant's power demand also
slows its neighbors, even when they occupy separate MIG
partitions. This shared control is the source of the
interference in Figure~\ref{fig:motivation}.

\begin{figure}
\centering
\includegraphics[width=0.94\columnwidth]{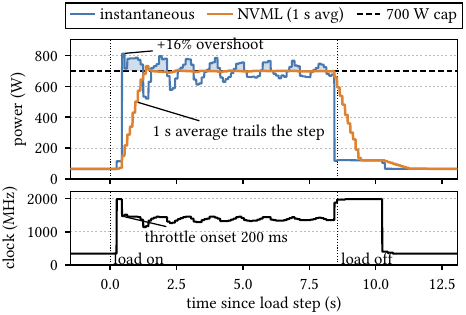}
\caption{One measured H100 step-load cycle (uniform-fill GEMM square
wave, 700\,W cap):
the ``instantaneous'' and one-second-average power readings
(top) and SM clock (bottom).}
\Description{H100 power, telemetry, and clock over one square-wave load
cycle.
The instantaneous reading rises above the target before
throttling begins, while the average reading lags both the load step
and the clock response.}
\label{fig:step}
\end{figure}

Second, exposed telemetry and observed clock adjustments are
slow relative to workload phase changes. On our H100, the
interface provides an average power reading over approximately
one second and an ``instantaneous'' reading that updates at
about 10\,Hz~\cite{nvidia-smi-manual,builtin-sensor-sc24}.
Figure~\ref{fig:step} illustrates the resulting lag after a load
step. The average reading initially remains near its previous
level while instantaneous power rises above the cap. We observe
throttling beginning about 200\,ms after the step, followed by
clock adjustments at roughly 100\,ms intervals. Before
throttling begins, the reported instantaneous board power
exceeds the target by 16\% on the H100. Serving workloads change power demand on much shorter
timescales. In our vLLM runs~\cite{vllm-sosp23} on the H100,
prefill- and decode-dominated iterations alternate every few
milliseconds and differ in sustained power by more than
100\,W. Training workloads likewise move through forward,
backward, and optimizer phases with different power demands.
A clock reduction triggered by one phase can therefore persist
into subsequent phases and, under sharing, affect other
tenants as well. These limitations motivate \sys's hardware support for fast
per-partition power sensing and independent voltage-frequency
control.

\section{\sys Design}
\label{sec:design}
\label{sec:char}

\begin{figure}[t]
\centering
\includegraphics[width=0.88\columnwidth]{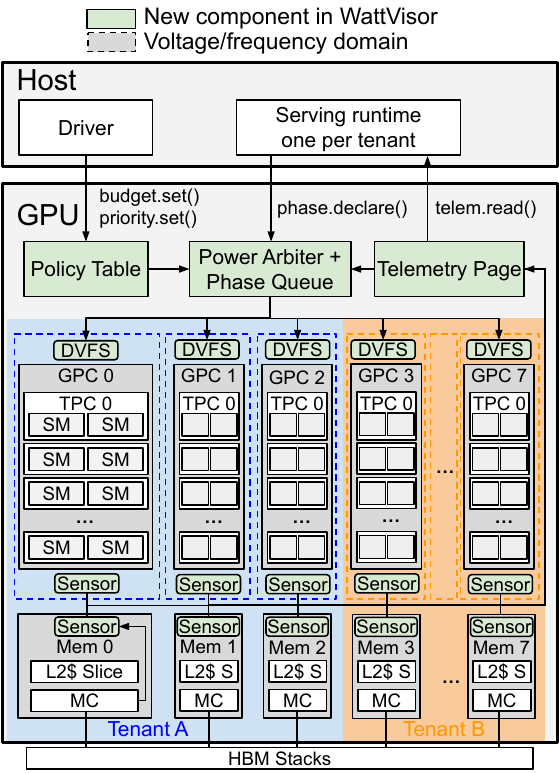}
\caption{\sys overview, new parts shaded. Each GPC gets its own
voltage and clock domain (dashed) and a current sensor, each memory
slice a current sensor, and the device a policy table, a power arbiter
with per-tenant phase queues, and a
telemetry page. GPCs and memory
slices are colored by tenant; the HBM stacks are shared.}
\Description{Block diagram: a host band with the driver and one
tenant runtime per tenant above a GPU
band with a policy table, a power arbiter with
per-tenant phase queues, and a telemetry
page; below them eight GPC tiles, each in its own dashed voltage and
clock domain with a DVFS block, SMs, and a sensor, and eight memory
slice tiles, each with a sensor, an L2 slice, and a memory controller;
GPCs and slices are colored by tenant; the HBM stacks below are
uncolored.}
\label{fig:concept}
\end{figure}

\sys gives power the four properties that compute and memory
already have under MIG:
\label{sec:background:goals}
\begin{itemize}
\item \textbf{Attribution (R1):} every watt is accounted for, either
  to a tenant or as shared device power.
\item \textbf{Isolation (R2):} subject to actuator limits, a
  priority-protected tenant that stays within its grant is not
  throttled because of a neighbor's power draw.
\item \textbf{Policy (R3):} when the cap is hit, software rather than
  a uniform device-wide clock cut decides how the required power
  reduction, and thus cap-induced throttling, is distributed across
  tenants.
\item \textbf{Work conservation (R4):} watts a tenant cannot spend can
  be borrowed by others rather than left unused. Borrowing may improve
  a tenant's performance but does not weaken the protection of R2.
\end{itemize}

To provide them, \sys adds power sensing and per-GPC actuation to the
GPU power controller, together with a software interface. Through the
interface the driver sets power policy and each tenant's runtime
declares its next phase (Figure~\ref{fig:concept}).

\subsection{Telemetry: sensors and counters}
\label{sec:design:telemetry}
\label{sec:char:telemetry}
\label{sec:char:tenancy}

\begin{figure}
\centering
\includegraphics[width=0.93\columnwidth]{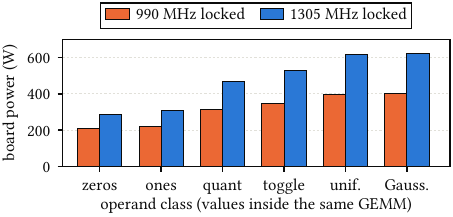}
\caption{Median board power of a fixed
$8192^3$ GEMM on H100 at two locked clocks, with only the operand values
varied.}
\Description{Grouped bars of median board power for six operand
classes at 990 and 1305 MHz locked clocks; power rises from zeros to
Gaussian-random inputs by more than two times.}
\label{fig:operand}
\end{figure}

Attribution (R1) requires direct measurement rather than dividing a
board-level total with a software model. Prior systems split the
board-level total in software using clocks, utilization, or activity
models~\cite{mig-power-partition,untangling-eurosys26}.
Such operand-blind estimates cannot be exact, because power
also depends on the data a workload operates on, not only on its clock,
utilization, and control flow
~\cite{hotpixels-sec23,input-dependent-power}.
Figure~\ref{fig:operand} runs one fixed GEMM
at each of two locked clocks and
changes only the values in its input matrices.\label{sec:char:operand}
At identical throughput, board power spans $2.15\times$ between all-zero
and Gaussian-random operands. An operand-blind model assigns the same
estimate to executions whose measured power differs by up to
$2.15\times$. This input dependence also appears in serving workloads.
With phase, batch size, and clock fixed, our Qwen2.5-7B measurements
show 95th-to-5th-percentile board-power ratios of $1.04$--$1.34\times$
across the measured executions. Attribution therefore needs measurements at the hardware
granularity from which MIG partitions are composed.

As Figure~\ref{fig:concept} shows, \sys measures power at MIG's
constituent units and aggregates it per partition through per-slice
power sensors. A GPC's \textbf{current sensor} can sit at the
fine-grained power-gating boundary that GPUs already have, at which
Jetson Orin, for example, power-gates its TPCs~\cite{jetson-orin-guide}.
A sensor is also added per memory slice to measure L2 and memory
controller (MC) power. The HBM stacks are off the die, so their energy
is estimated from memory controller activity counters, where the
data-dependent part varies by only $1.2$--$1.3\times$ compared with
$2.15\times$ for board power (Figure~\ref{fig:operand}). With these
components of a MIG instance measured, a tenant's dynamic energy is
accumulated in real time into its \textbf{energy counter}. Power not
assigned to any partition, that is, the HBM static and refresh floor,
the shared uncore, and the rest of the device floor, is treated as shared device power. The \textbf{telemetry page} (Table~\ref{tab:page}) at the GPU power controller collects the counters of all tenants, along with the device-level power
and limiter state, and the host and the arbiter read it with an ordinary
load.
\begin{table}[t]
\caption{Fields of the telemetry page, the
per-tenant phase queues, and the policy
table. Per-partition fields are indexed by tenant slot $t$.}
\label{tab:page}
\small
\setlength{\tabcolsep}{3pt}
\begin{tabular}{@{}ll>{\raggedright\arraybackslash}p{0.52\columnwidth}@{}}
\toprule
Field & Writer & Description \\
\midrule
\multicolumn{3}{@{}l}{\emph{Telemetry page}} \\
\textsc{inst\_power}$^*$ & sensors & latest device-wide board-power sample \\
\textsc{avg\_power}$^*$ & sensors & device-wide board power averaged over the vendor window \\
\textsc{limiter}$^*$ & limiters & active device-wide clock-event reason bits \\
\textsc{energy}[$t$] & counter &
energy accumulated for tenant $t$ \\
$P_{\mathrm{grant}}[t]$ & arbiter & power granted to tenant $t$ this interval \\
\midrule
\multicolumn{3}{@{}l}{\emph{Phase queue}} \\
\textsc{phase\_queue}[$t$] &
runtime & ordered queue of upcoming intensity classes \\
\midrule
\multicolumn{3}{@{}l}{\emph{Policy table}} \\
$P_{\mathrm{reserve}}[t]$ & driver &
tenant $t$'s admitted
baseline budget \\
$P_{\mathrm{burst}}[t]$ & driver &
tenant $t$'s maximum grant \\
\textsc{prio}[$t$] & driver & priority class of tenant $t$ \\
\bottomrule
\multicolumn{3}{@{}l}{\footnotesize $^*$Device-wide counterparts are exposed through NVML today.} \\
\end{tabular}
\end{table}

\subsection{Actuation: per-GPC DVFS}
\label{sec:design:actuation}
Isolation (R2) needs an actuator that can slow one partition without
slowing its neighbors, so \sys adds per-GPC DVFS. Per-GPC DVFS gives each partition its own operating point,
so lowering a
partition's clock can also lower its voltage rather than reducing only
the clock-dependent component of its power. Each GPC becomes a voltage
and clock domain.
An on-die switching regulator steps the GPC's supply down from the board
rail, and a clock generator synthesizes the GPC's frequency from the
shared PLL.
Intel's Ponte Vecchio GPU uses regulators on its base dies, package
inductors, and on-die capacitors to step a 1.8\,V rail down to about
0.7\,V for stacked compute tiles~\cite{gomes-ponte-vecchio-isscc22}.
Implementing one regulator per GPC would still require validating
voltage droop under GPC load steps and timing across the GPC--L2 boundary.
An integrated regulator in a graphics core's power-gate header has
driven that core's DVFS~\cite{kim-fivr-jssc16}, GPU DVFS schemes assume
per-domain regulators with nanosecond switching~\cite{pcstall-asplos23},
and recent accelerators split a core or a tile array into several DVFS
domains~\cite{xue-enpu-micro26,iced-micro24}.
With telemetry available on every tick and actuation completing within microseconds, a measure-and-actuate control loop can respond on microsecond-to-millisecond timescales rather than the roughly 100\,ms timescale of the current board-level interface.

\subsection{Software: policy and declarations}
\label{sec:design:split}
\label{sec:char:policy}

Two pieces of software write to the arbiter (Table~\ref{tab:interface}).
For Policy (R3), the driver writes the \textbf{policy table} on behalf of the operator.
It holds three entries per partition, a priority
class \textsc{prio}, with 0 the highest, and two power budgets.
$P_{\mathrm{reserve}}$ is the power reserved for a partition,
available whenever it needs it.
$P_{\mathrm{burst}}$ is the maximum grant the partition may
receive, including headroom borrowed when other partitions under-use
their reservations.
Setting it equal to the reservation disables borrowing.

The driver admits an explicit policy only if
$0 \leq P_{\mathrm{reserve}}[t] \leq P_{\mathrm{burst}}[t]$ for every
partition and the sum of the reservations fits below the device cap
after accounting for shared device power. Admission treats the full
reservation as committed even while its unused portion is temporarily
lent to another partition. Priority decides where headroom goes, from the highest priority down,
and where the cut is taken when the cap is hit, from the lowest priority
up. It therefore sets a tenant's protection from competing demand, but
it does not excuse the tenant's own draw above its grant.
With no explicit policy, reservations default to zero, burst
limits default to the device cap, and all partitions are best effort at
the same priority. The arbiter resolves ties at a common clock,
reproducing today's uniform device-wide throttling.

Policy bounds the power granted to each tenant, but not when
the tenant needs that grant. An actuator that reacts only to measured demand lags it by a control
interval, and the work runs its first interval at the wrong clock. The
runtime, however, knows the next phase before it launches it. Each tenant's runtime \textbf{declares} its phases, without privilege. A phase is any unit of work whose upcoming intensity the runtime can
identify, such as a serving iteration, a training forward, backward, or
optimizer segment, a solver sweep, or a frame.
Before dispatching a phase, the runtime enqueues its intensity
class in the partition's own phase queue. The launch follows the declaration, so the arbiter can set the clock and voltage before the work arrives.

\begin{table}
\caption{The \sys software interface. The privileged host configures policy, and each tenant declares phases and reads only its own telemetry and grant.}
\label{tab:interface}
\small
\setlength{\tabcolsep}{3pt}
\begin{tabular}{@{}l>{\raggedright\arraybackslash}p{0.54\columnwidth}l@{}}
\toprule
Operation & Arguments / view & Who \\
\midrule
\textsc{budget.set} &
partition, reservation, burst (W) & host (priv.) \\
\textsc{priority.set} & partition $\to$ priority class & host (priv.) \\
\midrule
\textsc{phase.declare} & intensity class, into the caller's own
queue & runtime \\
\textsc{telem.read} & own energy; interval power from successive reads & tenant \\
\textsc{grant.read} & own grant for the current interval & tenant \\
\bottomrule
\end{tabular}
\end{table}

\subsection{Power arbiter control logic}
\label{sec:design:arbiter}

Work conservation (R4) and the policy of R3 need one place that decides,
every tick, how the cap is split among partitions. \sys adds a
\textbf{power arbiter} that implements this control logic from the
policy table, the fast per-partition power measurements, and the
declared phases (Algorithm~\ref{alg:arbiter}). It runs in the GPU's
power-management firmware or in dedicated logic. Each tick, microseconds to a millisecond apart, it converts the device
budget into per-partition grants and programs each clock from its grant.

\textit{Estimating the initial power from the intensity class.} A
declared class indexes a power table $P_c(f)$, the power that a unit of
die share draws in class $c$ at clock $f$. The driver loads the table
for the GPU model, profiled offline for each class across the clock
range. Given a partition's share of the die $s[t]$ and its declared
class, the arbiter estimates the power the phase needs at full clock as
$s[t]\,P_{c[t]}(f^{\max}[t])$ (line~6). The estimate is then calibrated online by the partition's own counter
(line~2). For each partition and class, the arbiter keeps the ratio of
measured power to the table's prediction at the clock in force, smoothed
over a few ticks ($k[t,c]$, line~3), and scales the class's curve by
this ratio, so that the need becomes
$k[t,c]\,s[t]\,P_{c[t]}(f^{\max}[t])$ (line~6). An unseen class starts
with scale 1, and idle samples do not update a class scale. A tenant
that declares nothing is assumed to run the heaviest class it has run
before, the fallback class of line~6, and it counts as idle only when it
declares so.

\begin{algorithm}[t]
\caption{The power arbiter. $P_{\mathrm{shared}}$: shared device power; $P_c(f)$: power of a unit of die share in
intensity class $c$ at clock $f$; $s[t]$: partition $t$'s share of the
die; $f^{\max}[t]$, $f^{\min}[t]$: its clock ceiling and floor;
$c^-[t]$, $f^-[t]$, $P^-_{\mathrm{grant}}[t]$: the class, clock, and
grant in force during the last interval;
$k[t,c]$: its curve scale, learned per
partition and class; $\mathit{charge}[t]$: its outstanding charge by fault.}
\label{alg:arbiter}
\small\raggedright
\begin{algorithmic}[1]
\While{a tick fires or a declared phase changes}
\Statex \hspace{\algorithmicindent}\textcolor{black!55}{$\triangleright$ \textit{Measure}}
\State $P = P_{\mathrm{shared}} + \sum_t p[t]$
\Comment{$p[t]$:
\textsc{energy}$[t]$ differenced over the last interval, divided by
its length}
\State $k[t,c^-[t]]$
$\gets \textsc{Ewma}\big(p[t] \,/\,s[t]\,
P_{c^-[t]}(f^-[t])\big)\;\forall t$
\Comment{update the scale for the class and clock in force while the
energy accumulated; skip idle samples}
\State $P_{\mathrm{trim}} \gets \mathrm{clip}\big(P_{\mathrm{trim}} + k_i\,(P - \mathit{device\_cap})\,\Delta t,\allowbreak\; 0,\; \tfrac{1}{2}(\mathit{device\_cap} - P_{\mathrm{shared}})\big)$ \Comment{integral trim with gain $k_i$}
\Statex \hspace{\algorithmicindent}\textcolor{black!55}{$\triangleright$ \textit{Feed-forward, from the declared phases}}
\ForAll{partitions $t$}
  \State $\mathit{need}[t] =$ $k[t,c[t]]$$\,s[t]\,P_{c[t]}(f^{\max}[t])$
  \Comment{$c[t]$: declared or fallback class; 0 only if
  declared idle}
  \State $P_{\mathrm{grant}}[t] = \min(P_{\mathrm{reserve}}[t],\; \mathit{need}[t])$ \Comment{the rest is lendable}
\EndFor
\Statex \hspace{\algorithmicindent}\textcolor{black!55}{$\triangleright$ \textit{Lending, by priority}}
\State $\mathit{headroom} = \mathit{device\_cap} - P_{\mathrm{shared}} - P_{\mathrm{trim}} - \sum_t P_{\mathrm{grant}}[t]$
\State $P_{\mathrm{grant}} = \textsc{Lend}(\mathit{headroom}, P_{\mathrm{grant}}, P_{\mathrm{burst}}, \mathit{need}, \textsc{prio})$ \Comment{in priority order, each up to $\min(P_{\mathrm{burst}}[t], \mathit{need}[t])$; if negative, lowers grants from the lowest priority up, ties to the same clock}
\Statex \hspace{\algorithmicindent}\textcolor{black!55}{$\triangleright$ \textit{Charge by fault, from the measured power}}
\State $(P_{\mathrm{grant}}, \mathit{charge}) = \textsc{ChargeByFault}(P - \mathit{device\_cap},\allowbreak\; p - \max(P^-_{\mathrm{grant}}, P_{\mathrm{reserve}}), P_{\mathrm{grant}}, \textsc{prio}, \mathit{charge})$ \Comment{each partition's excess over the larger of the grant it held and its reservation; the largest excess pays first, priority 0 only its own; the cut adds to $\mathit{charge}[t]$}
\Statex \hspace{\algorithmicindent}\textcolor{black!55}{$\triangleright$ \textit{Clocks}}
\ForAll{partitions $t$}
  \State $f[t] = f^{\min}[t]$ if $t$ is idle, else
  $P_{c[t]}^{-1}\big(P_{\mathrm{grant}}[t] / ($
  $k[t,c[t]]$$\,s[t])\big)$
  \Comment{clamped to $[f^{\min}[t], f^{\max}[t]]$ and programmed
  with its voltage on $t$'s own V-f curve;
  a new non-idle declaration from an idle partition
  triggers the tick that raises its clock before dispatch}
\EndFor
\EndWhile
\end{algorithmic}
\end{algorithm}

\textit{Feed-forward.} For each partition, the arbiter reads the
declared phase at the head of its queue, estimates the watts that phase
will need at full clock (line~6), grants up to that need (line~7), and
programs the clock that the declared curve maps the grant to (line~12).
The inverse curve is clamped to the partition's clock floor and
ceiling. The part of a
partition's reservation that its declared phase cannot use is not
granted. It joins the headroom (line~8), which the other partitions
receive in priority order (line~9). The loan is taken back when the
lender's next declaration is processed, before that phase is dispatched.

\textit{Closed loop.} Declared phases are predictions, so the arbiter
corrects them with measurement. Each tick it differences the energy
counters (line~2), updates
the partition-and-class scale
for the phase that just ran (line~3), and compares the device total
with the cap in two ways.
The learned scale corrects future phase estimates. An integral
trim compensates persistent device-level error and decays while the
total stays under the cap (lines~4 and~8), while fault charging assigns
transient overruns to tenants whose measured draw exceeded their grants
(line~10).
A partition's excess is the positive difference between its measured
power and the larger of the grant it held in that interval and its
reservation, so a tenant within its reservation is never charged for a
wrong declaration. Nothing is
charged while the device is under the cap. Otherwise the arbiter lowers
grants in order of decreasing excess until the overrun is covered. A
priority-0 partition is lowered only by its own excess, so a protected
tenant within its grant
is not charged for a neighbor's
excess. Any other partition can be lowered by the whole remaining
overrun, so a lower priority also absorbs what the estimates missed.
The charge is a balance that the partition
carries. Each cut adds to it, it is taken off the grant every tick, it is
released over a few milliseconds, and it is cleared by a declaration of
another class. Redeclaring does not shed a charge for long, since the
scale the counter taught the arbiter stays with each class and the new
grant already matches the draw. A partition that keeps drawing above its grant therefore
settles at the clock its grant affords instead of alternating between
full clock and a cut.
A false declaration can therefore cause at most one control
interval of excess power before feedback corrects and charges it.

Together, the three parts of the arbiter serve one purpose. The policy
table and the priorities decide how the cap is split into grants.
Feed-forward applies the matching voltage and clock before a phase draws
its power. The closed loop returns every partition to the allocation the
policy prescribes when the workload changes or a declaration is false.

\section{Evaluation Methodology}
\label{sec:eval}

We evaluate \sys in calibrated simulation. We extend
Vidur~\cite{vidur-mlsys24}, an open-source discrete-event LLM serving
simulator reported to predict inference latency within 9\% of hardware
measurements, with a power and clock model calibrated on the H100 and
B200. We then implement \sys's controller and the legacy governor in the
calibrated simulator to study the controller's effects.

\subsection{Performance simulator with \sys}

We model an iteration's duration at clock $f$ as $t(f) =
t_{\mathrm{cpu}} + t_{\mathrm{gpu}}\, (\alpha + (1-\alpha)
f_{\mathrm{ref}}/f)$, where $\alpha$ is the phase's clock-insensitive
fraction. Here, $t_{\mathrm{cpu}}$ is clock-insensitive host time and
$t_{\mathrm{gpu}}$ is the phase's GPU time at the reference clock
$f_{\mathrm{ref}}$. We fit $\alpha$ for each phase from the tenants'
locked-clock measurements (\S\ref{sec:eval:workloads}). The simulator advances in
100\,\textmu s controller ticks. At each tick, it first advances work
and accumulates energy over the preceding interval using the clocks
already in effect, then runs the controller and applies the selected
clocks for the next interval. A phase declaration reaches the arbiter
before the corresponding work is released, so the feed-forward grant is
in effect for the phase's first tick. The arbiter's integral trim has a
gain of $10\,\mathrm{s}^{-1}$. A fault charge decays by 10\% per tick,
corresponding to an approximately 1\,ms time constant. Each
per-partition, per-class curve scale is updated by an exponential moving
average that assigns weight 0.3 to the newest observation.

\subsection{Power model and calibration}
\label{sec:eval:calib}

\begin{figure}[t]
\centering
\includegraphics[width=0.94\columnwidth]{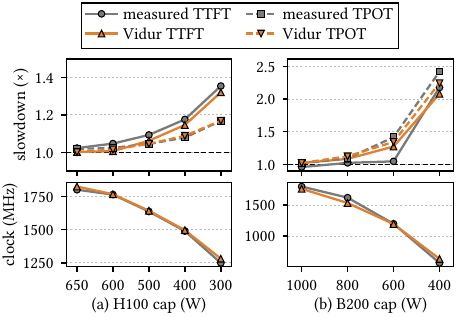}
\caption{The calibrated legacy-governor model against hardware for the Figure~\ref{fig:motivation} scenario on (a) the H100 and (b) the B200.}
\Description{Hardware measurements and simulated legacy-governor slowdowns across power caps on H100 and B200.}
\label{fig:calib}
\end{figure}

The power and clock model (Table~\ref{tab:plant}) is calibrated with
traces measured on the H100 and B200.
In the \sys model, each partition independently selects an
operating point on the device-level voltage--frequency curve calibrated
for that GPU, down to the point at which voltage reaches its floor, at
about 1000\,MHz,
and pays the static power of its own GPCs at its own voltage.
The model places
70\% of the measured static power
in the GPCs and 30\% in the shared uncore, which is assigned the voltage the fastest partition requires.

Each partition's GPC-domain power passes through its regulator at 93\%
efficiency at full voltage, falling to 85\% at the floor. This
efficiency range is an assumption. It is optimistic relative to the
44--87\% that DVFS-capable integrated regulators report at reduced
output~\cite{xue-enpu-micro26,kim-fivr-jssc16}, and it rests on the
narrow voltage swing above the floor. For comparison, Intel reports
about 78--86\% efficiency for Ponte Vecchio over the 8--34\,A range
shown in its regulator characterization~\cite{gomes-ponte-vecchio-isscc22}.

On-die memory-slice power is modeled separately, and off-die HBM power
is represented by a calibrated memory-rail term corresponding
to
the memory-controller estimate of
\S\ref{sec:design:telemetry}.
These memory components physically bypass the per-GPC
regulator. The model applies the regulator loss to the batch tenant's
GPC-domain power only and, for conservatism, to the interactive
tenant's whole class curve, including its memory share.
Calibration and validation proceed in three steps. First, the
legacy-governor dynamics. The calibrated H100 model reproduces the
legacy governor's throttle onset, overshoot, settled clock, and idle
clock-down within 13\% on the step trace of Figure~\ref{fig:step}. On
low-cap bursts held out from calibration, it reproduces the onset within
about 20\% and the settled power and clock within 3\%.

Second, the co-located serving pair. For the Figure~\ref{fig:motivation}
scenario, the two tenants' power-versus-clock behavior on the H100 is
calibrated on that figure's alone runs and one together run at 300\,W.
The B200 device and tenant power-clock curves are refitted on that GPU's
own locked-clock profiles, and its legacy-governor timing on the B200
step trace, with a detection latency of 185\,ms and an idle clock-down
time constant of 3.2\,s against 150\,ms and 0.68\,s on the H100. The
remaining together runs are held out. No \sys result is used for
calibration. All reported \sys outcomes are simulation predictions.

Figure~\ref{fig:calib} compares the resulting legacy model with the
measurements. On the H100, the simulated legacy governor differs from
the measured TTFT and TPOT slowdowns by at most $0.04\times$ across the
plotted caps and settles at the measured clock. On the B200, the model
follows the measured slowdown at every cap except 600\,W. At 600\,W, the
measured TTFT remains flat while TPOT changes, a divergence that the
model's fixed clock-sensitivity parameter for each phase does not
capture.

Third, the batch tenant's standalone model. At the locked-clock points
used to fit the model, its board-power error is within 3\% and its
throughput error is within 9\%. These locks cover the clocks the batch
partition runs at under \sys.

\subsection{Workloads}
\label{sec:eval:workloads}

The two-tenant scenario is that of Figure~\ref{fig:motivation}
(\S\ref{sec:intro}). Each tenant occupies one three-slice MIG instance.
The interactive tenant runs Qwen2.5-1.5B at 1\,req/s with 1024-token
prompts and 64--512 output tokens. The batch tenant runs Qwen2.5-7B,
offered at 8\,req/s with 2048- or 4096-token prompts and 16--32 output
tokens. Interactive requests arrive as a Poisson process, and the output
lengths of both tenants are drawn uniformly from the stated ranges per
request. In simulation, the batch prompts alternate between 2048 and
3072 tokens, the context limit of the operator profiles, and the H100
batch queue is kept saturated because the offered 8\,req/s exceeds what
the slice serves. On the B200 the batch arrivals are Poisson at
8\,req/s.

The tenants are modeled using operator profiles collected on a
three-slice MIG instance of each GPU at several locked clocks. When run
alone on its three-slice H100 instance, the interactive tenant has a
median TTFT of 15\,ms and a median TPOT of 4.0\,ms across the evaluated
caps, in both measurement and simulation. Each simulated configuration
runs for 120\,s and is repeated with three random seeds.

\begin{table}
\caption{The GPU power model and its H100 calibration.}
\label{tab:plant}
\small
\setlength{\tabcolsep}{3pt}
\begin{tabular}{@{}>{\raggedright\arraybackslash}p{0.30\columnwidth}
>{\raggedright\arraybackslash}p{0.66\columnwidth}@{}}
\toprule
Component & Model and calibrated values \\
\midrule

Power demand &
interactive tenant: per-class power curves interpolated through its measured locked-clock points; batch tenant: GPC-domain power curve interpolated through its measured locked-clock-alone points, plus an HBM term of 20\,W per GHz outside the GPC regulator; shared base floor 63\,W, plus the uncore's static power, 30\% of the static-power delta at the fastest partition's voltage \\

Calibration GEMM throughput &
linear in SM clock
($0.49\,(\mathrm{TFLOP/s})/\mathrm{MHz}$) \\

Clock limits &
345\,MHz idle, 1980\,MHz unloaded boost, 1830\,MHz loaded; internal
tensor-load limit 1665\,MHz \\

Board dynamics &
first-order power response ($\tau$ 0.05\,s rise, 0.06\,s fall);
legacy device clock up-slew $\tau$ 4\,ms; modeled instantaneous-power ceiling 827\,W \\

Legacy governor &
controller delay
150\,ms
(about 200\,ms from the load step to observed throttling after
plant response),
internal update period 25\,ms,
integral gain 14\,MHz/(W$\cdot$s), idle clock-down $\tau$ 0.68\,s,
and a 1\,s telemetry window \\

\bottomrule
\end{tabular}
\end{table}

\subsection{Hardware cost}
\label{sec:design:cost}

We estimate the cost of the added hardware from its parts.

\textbf{Sensors.} The sensors are one current sensor at the input of
each per-GPC regulator and one on the supply branch of each on-die
memory slice. They use replica transistors and a shared ADC, an
arrangement proposed for per-core current sensing in server
processors~\cite{ibm-pg-current-patent,intel-current-sensor-patent}. A
current-to-digital converter of this class occupies 0.016\,mm$^2$ in a
180\,nm process~\cite{karimpour-didc24}, so one converter per GPC and memory-slice sensor totals under
0.4\,mm$^2$ before technology scaling. A 3\,nm CPU budgets power in
sub-50\,\textmu s intervals from on-die sensors~\cite{lu-odps-isscc25},
and a 28\,nm SoC measures a core's supply power within 5\% at 1\,\textmu s
sample time for 0.3\% of its die~\cite{cochet-asscc16}.

\textbf{Actuators.} The voltage and clock domains are the largest
item. Prior work synthesized and laid out four regulator-backed domains
on a small NPU core, then projected the design to 600--830\,mm$^2$
accelerator dies~\cite{xue-enpu-micro26}. It puts the DVFS-capable
regulators at 1.9--2.2\% of the die (1.3--1.5\% above a fixed-voltage
regulator) and the level shifters that independent voltages need at
0.4\%. Using these normalized areas as a first-order scaling point, we
budget about 3\% of an H100-class die for eight GPC regulator domains
and their level shifters.

\textbf{Logic.} Each partition adds a 64-bit energy counter, and each
memory controller adds a multiply-accumulate on the activate, read, and
write counts it already keeps. The telemetry page, the phase queues, and
the policy table hold under a kilobyte of state across MIG's seven
instances. The arbiter itself runs as firmware on the microcontroller
that already executes the vendor's power-capping
loop~\cite{peres-ospert13}, or on an added core. An Ibex-class RV32 core
is 18.9\,kGE, about 0.027\,mm$^2$ in 65\,nm~\cite{ibex-lowrisc}, and
with a few tens of kilobytes of SRAM the pair stays well under a square
millimeter even in that process, negligible next to the regulators.

\textbf{Clock-domain crossings.} Independent frequencies need
clock-domain crossings at the GPC's crossbar and L2 boundaries. The same
projection puts asynchronous crossings at a further 0.5\% of the die. If
the existing GPC-to-crossbar boundaries cannot be reused for the
crossing, we budget another 0.5 percentage points for them.

\textbf{Total.} We project \sys to add about 3 to 3.5\% of die area,
dominated by regulators and crossings, plus sub-kilobyte state and a
small arbiter datapath.

\section{Results}
\label{sec:results}

We evaluate \sys in four parts. \S\ref{sec:eval:qos} returns to the
Figure~\ref{fig:motivation} scenario and checks that under a cap only
the software-selected partition is throttled, with none of the cap left
unused. \S\ref{sec:eval:ticks} shows the arbiter tick by tick on a
synthetic pair. \S\ref{sec:eval:sens} varies the design's own parameters and the
interactive load.
\S\ref{sec:eval:beyond} compares \sys with the legacy governor and with
software alternatives.

\subsection{Latency Protection and Throughput Tradeoffs}
\label{sec:eval:qos}
\label{sec:eval:sweep}
\begin{figure}[t]
\centering
\includegraphics[width=0.94\columnwidth]{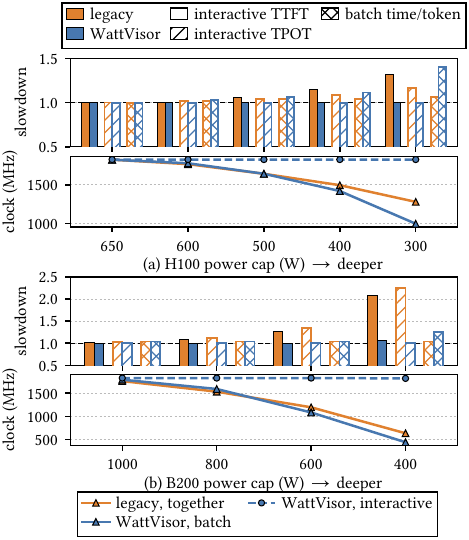}
\caption{The Figure~\ref{fig:motivation} scenario on Vidur on (a) the H100
and (b) the B200, under the legacy governor and under \sys. Top of
each: the interactive tenant's median TTFT and TPOT and the batch
tenant's time per token, each relative to that tenant running alone
on the same partition at the same cap. Bottom of each: the clocks.}
\Description{Bar charts of interactive TTFT and TPOT and batch time per token versus power cap under the legacy governor and WattVisor, on the H100 and the B200, with the clocks below; the WattVisor bars stay near one.}
\label{fig:vidur_mirror}
\end{figure}

Figure~\ref{fig:vidur_mirror} shows results with WattVisor under the same condition as Figure~\ref{fig:motivation}. The interactive tenant is reserved its full-clock prefill need at priority 0, 125\,W on the H100, and the batch tenant holds the rest of the envelope at priority 1, with both burst limits at the envelope.
By directing
throttling to the batch partition, \sys preserves the
interactive tenant's standalone median latency across all
evaluated H100 caps and on the B200 down to 600\,W.
On the H100 at 300\,W, it eliminates the legacy governor's
$1.32\times$ interactive slowdown at the cost of a 29\%
reduction in batch throughput relative to running alone. Lending
raises batch throughput 25\% over the same arbiter with lending off,
102 against 81\,tok/s.

On the B200 at 400\,W, however, \sys reaches its actuator
limits. The device draws 171\,W even with all SM clocks at
their floor, largely due to memory and uncore power outside
per-partition voltage-frequency control. Even with the batch
partition at 440\,MHz, the available budget cannot satisfy
the interactive tenant's reservation. The interactive tenant
therefore incurs a $1.07\times$ slowdown, while batch
throughput falls by 20\% relative to running alone.
Admission control that accounts for this power floor would
reject the reservation at 400\,W. Extending protection to
this operating point would require additional memory-side
power control.

\begin{figure}
\centering
\includegraphics[width=0.94\columnwidth]{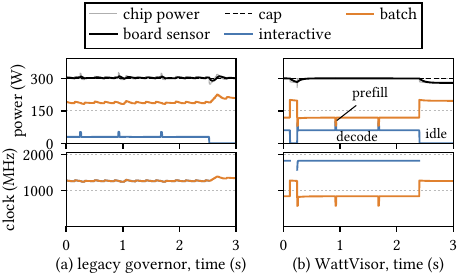}
\caption{Three seconds of the H100 pair at a 300\,W cap: device power
(chip demand and the board sensor) and each partition's dynamic
power against the cap (top), and each partition's clock (bottom).}
\Description{Six small time-series panels: device power, per-partition power, and per-partition clock, legacy governor on the left and WattVisor on the right.}
\label{fig:trace}
\end{figure}

Figure~\ref{fig:trace} further shows the power and clock frequency differences over three seconds at 300\,W
on the H100. Under \sys, the batch
partition's clock follows the interactive tenant's phases:
it runs near 840\,MHz during decode, drops during prefill
bursts, and rises to 1260\,MHz during idle gaps. These
adjustments illustrate how \sys protects the interactive
tenant's reservation while lending unused power to the batch
tenant, keeping device power near the cap throughout.

\subsection{Arbiter control under different scenarios}
\label{sec:eval:ticks}

\begin{figure*}[t]
\centering
\includegraphics[width=\textwidth]{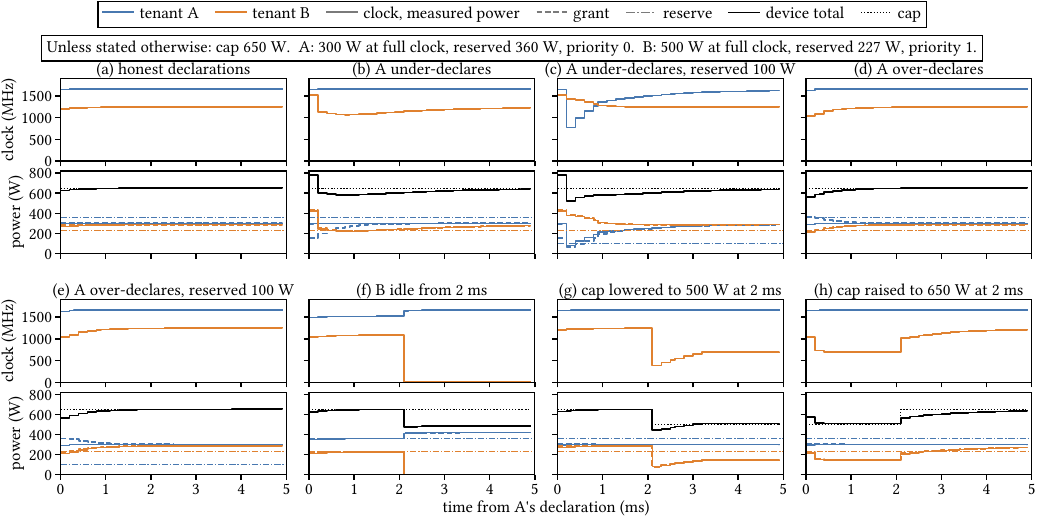}
\caption{Transient behavior during the first 5\,ms after priority-0
tenant A declares a burst alongside saturating priority-1 tenant B under
different conditions, in an H100-calibrated simulation with 100\,$\mu$s
control ticks. Top: clocks. Bottom: each tenant's measured power against
its grant and reservation, and the device total against the cap.}
\Description{Eight cases arranged in two rows of four, each with
a clock panel above a power panel. Traces show the first five
milliseconds after A's declaration, covering accurate and inaccurate declarations, reservation limits, lending when B becomes idle, and a cap decrease and increase.}
\label{fig:declare}
\end{figure*}

Figure~\ref{fig:declare} tests the arbiter of \S\ref{sec:design:arbiter}
tick by tick on a synthetic pair under false declarations,
reservations above and below a tenant's need, lending, and cap
changes. Tenant A declares a burst at time zero beside tenant B, which
saturates its share. At full clock the two need 800\,W against a
650\,W cap, so the cap binds while A is active (reservations and
priorities in the figure). The class A declares
is new to the arbiter, so its scale starts at one.

With honest declarations (a), A is granted its 300\,W need, 60\,W under
its reservation, and B holds its 227\,W reservation plus that loan. At
A's declaration, B's clock is cut from 1665 to about 1200\,MHz in the
same tick, A runs at full clock, and the device is at the cap. When A
declares a class of half its intensity (b), its first grant is 158\,W.
The underestimate leaves false headroom for B, and the device overshoots
to 782\,W for two ticks. A stays within its 360\,W reservation, so it is
not charged. The overrun is taken from the loan B holds, and B's clock
dips to 1070\,MHz before A's scale is learned and the loan is reclaimed.
When A makes the same false declaration with only a 100\,W reservation
(c), its draw exceeds what it is entitled to, and the charge by fault
cuts it to 775\,MHz. As its scale is learned, priority lends it the
unreserved headroom, and it is back at 1500\,MHz two milliseconds in and
1630\,MHz at five. The lie costs A the transient, not the headroom its
priority entitles it to. When A declares a heavier class than it runs
(d), it holds watts that could have been lent to B until its scale
falls, and with only a 100\,W reservation (e) its priority lends it the
whole unreserved headroom on the strength of the claim. A one-shot false
declaration therefore costs a transient of a few milliseconds.
Reservation and priority decide which tenant is throttled.

The arbiter also follows changes in the workload and in the cap. When B
goes idle at 2\,ms and A's burst limit is the cap (f), A borrows above
its reservation in the next tick, from 360 to 411\,W and from 1520\,MHz
to full clock. When the cap is lowered to 500\,W at 2\,ms (g), the
shortfall is taken from the lowest priority up in the same tick. B is
cut from 1240 to 390\,MHz and recovers to about 700\,MHz as the trim
settles, while A, within its reservation, keeps full clock throughout.
When the cap is raised from 500 to 650\,W at 2\,ms (h), B, which the
lower cap had held at 690\,MHz below its reservation, is granted the new
envelope in the same tick and climbs to 1210\,MHz by 5\,ms. In every
case the closed loop returns each partition to the allocation the policy
prescribes within a few milliseconds.

\subsection{Sensitivity test}
\label{sec:eval:sens}
\label{sec:eval:ablation}

\begin{figure}
\centering
\includegraphics[width=\columnwidth]{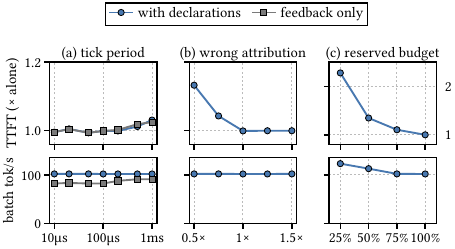}
\caption{Sensitivity at 300\,W on the H100: (a) the
arbiter's tick period, with declarations and with feedback only, (b) wrong telemetry attribution, the batch tenant's counter reading
scaled while the device total stays exact, and (c) the interactive
tenant's reservation as a share of its prefill need.}
\Description{Three columns of two panels: TTFT ratio above, batch tokens
per second below, against tick period, the scaling of the batch tenant's counter, and the reservation.}
\label{fig:sens}
\end{figure}

Figure~\ref{fig:sens} varies three parameters of the design at 300\,W on
the H100 and reports the interactive tenant's median TTFT relative to
alone and the batch tenant's throughput. TPOT, not shown, stays at
$1.00\times$ in (a) and (b), since decode is steady and inside the
reservation, and rises in (c) only once the reservation falls below
what decode draws.

\paragraph{Arbiter tick period.} With declarations, a tick of
10 to 500\,\textmu s keep
the interactive tenant's TTFT within $1.01\times$ its same-cap
standalone value, with batch throughput at 102\,tok/s.
At 1\,ms, TTFT rises to $1.03\times$ because the energy samples
used for online power-curve calibration increasingly span phase
boundaries. Without declarations, feedback alone keeps TTFT within
$1.03\times$ across all tested periods. However, batch throughput
is approximately 20\% lower at the shortest ticks and 10\% lower
at 1,ms than with declarations, because the arbiter lacks advance
knowledge of unused budget in upcoming phases. These results show that reservations provide latency protection,
phase declarations improve budget lending, and sub-millisecond
ticks limit calibration errors caused by measurements spanning
phases.

\paragraph{Wrong telemetry attribution.} We scale the batch tenant's counter while the device total stays exact, so the power the batch
counter misses is read on the interactive tenant's counter, and the
other way round. When the batch counter reads low, by a quarter and by
half, the interactive tenant is charged for excess it does not draw and
slows to $1.04\times$ and $1.13\times$. When the batch counter reads
high, the batch tenant absorbs the charge and the interactive tenant is
untouched. An error in the split hurts whoever is over-read, in
proportion to the error, while the device stays under the cap.

\paragraph{Reserved budget.} Figure~\ref{fig:sens}c reserves the
interactive tenant 100-25\% of its prefill need, with the
batch tenant holding the rest at priority 1. The reservation sets the pair's point on a Pareto front between the
interactive tenant's latency and the batch tenant's throughput, a cost
and performance trade-off axis that one device clock does not offer.

\paragraph{Shared voltage domain.} We remove the per-GPC regulator, and
its conversion loss with it, and keep only a clock divider per GPC on the
shared rail. The rail stays at the interactive partition's voltage, so a
slowed batch partition sheds only the linear part of its dynamic power
and none of its static power. At 500\,W the batch tenant delivers 31\% less than under
the full design, 115 against 166\,tok/s, and the interactive tenant is
slowed $1.08\times$.

\paragraph{Heavier interactive load.} At 2 and 5\,req/s the interactive
tenant's bursts are more frequent and its decode leaves less to lend.
\sys still holds it at $1.00\times$ at 500 and 300\,W, where the legacy
governor slows it $1.10\times$ and $1.41\times$, and the batch tenant
pays for the extra watts its neighbor uses, up to 3\%
of its throughput at 500\,W and 11 to 17\% at 300\,W.

\paragraph{Pessimistic hardware assumptions.} Pessimistic hardware costs batch
throughput, not protection. At 300\,W a regulator efficiency of 85 to
65\% leaves the batch tenant 13\% less throughput, a 30/70 static split 9\% less, and a 20\,ms up-slew slows the
interactive tenant $1.03\times$ at no cost to the batch tenant. All
three together give $1.03\times$ and 55\% of the batch tenant's alone
throughput (Figure~\ref{fig:pareto}).

\subsection{Comparison with software alternatives}
\label{sec:eval:beyond}
\label{sec:eval:latency}
\label{sec:eval:sharedrail}
\label{sec:eval:gen}

\begin{figure}
\centering
\includegraphics[width=0.98\columnwidth]{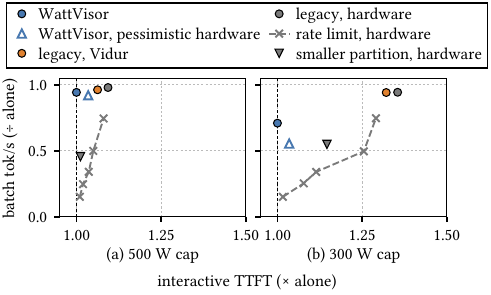}
\caption{The two tenants' outcomes at (a) 500\,W and (b) 300\,W on the
H100, each relative to that tenant alone on the same partition at the same cap, under the legacy governor, \sys with the
interactive tenant's full reservation, the same under the pessimistic
hardware assumptions of \S\ref{sec:eval:sens} (open triangle), and two
software alternatives, request rate limiting and a smaller partition,
measured on the H100.}
\Description{Two scatter plots of interactive slowdown against batch throughput at 500 W and 300 W.}
\label{fig:pareto}
\end{figure}

There are two ways to protect the interactive tenant in software, both
measured on real H100 hardware with the pair of Figure~\ref{fig:motivation}.
One is to rate-limit the batch tenant's requests so that board power
stays under the cap and the shared clock stays high, as a fixed
request-rate cap and as a user-space loop on instantaneous power
(Figure~\ref{fig:pareto}). It runs into the problem of
\S\ref{sec:background}. A rate limit controls mean power, but the
governor reacts to instantaneous excursions, and the batch tenant's
prefill pulses still cross the cap whenever they coincide with the
interactive tenant's own. At 300\,W only a limit to 15\% of the batch
tenant's rate returns the interactive tenant to $1.02\times$, and \sys dominates this front with $1.00\times$ and 71\% of the batch
throughput. Even under the pessimistic hardware assumptions of
\S\ref{sec:eval:sens} it stays above the front, at $1.03\times$ and 55\%. The other way is to give the batch tenant a smaller partition. With the
batch tenant on a two-slice MIG instance, the split is fixed and cannot
follow load. The
batch tenant delivers about half of what its three-slice instance
delivers alone, because the smaller slice also halves its KV cache and
memory share, and the interactive tenant is still slowed at the low caps, $1.15\times$
at 300\,W against $1.03\times$ for pessimistic \sys at the same batch
throughput (Figure~\ref{fig:pareto}).

\section{Related Work}
\label{sec:related}

\paragraph{CPU power accounting and allocation.}
Prior CPU and OS work treats power as a resource that can be
accounted for and allocated.
RAPL exposes energy counters and power caps at package and
domain granularity~\cite{rapl-islped10}, while
SST-CP uses per-core priorities to distribute power among cores
under package-level constraints~\cite{intel-sstcp}.
OS-level systems meter and manage power for applications and virtual
machines~\cite{ecosystem-asplos02,virtualpower-sosp07,joulemeter-socc10,
powercontainers-asplos13}.
At cluster scale, Thunderbolt~\cite{thunderbolt-osdi20} preferentially
throttles low-priority tasks to enforce a power cap.
These systems establish the accounting-and-allocation model
that \sys applies within a partitioned GPU.

\paragraph{GPU and accelerator power management.}
GPU DVFS has been studied at many spatial and temporal
granularities~\cite{mittal-dvfs-survey}, down to
microseconds~\cite{pcstall-asplos23,ssmdvfs-date25}, and
ReGate~\cite{regate-micro25} power-gates NPU components.
Integrated regulators have driven fast DVFS within a graphics
core~\cite{kim-fivr-jssc16}, and ICED and eNPU split CGRA tiles and
NPU components into separate voltage-frequency
domains~\cite{iced-micro24,xue-enpu-micro26}.
GPU-CAPP~\cite{gpucapp-hipc18} is the closest predecessor. Under
chip-wide power feedback, per-SM voltage-frequency controllers steer
power toward the SMs expected to benefit. It optimizes performance under a chip-level target without
tenant-level accounting, reservations, or priorities.
At serving and cluster scales, POLCA~\cite{polca-asplos24} caps
frequency by priority under row-level power oversubscription, and
DynamoLLM~\cite{dynamollm-hpca25} and throttLL'eM~\cite{throttllem-hpca25}
tune whole-GPU frequency and instance configuration for
energy-efficient serving.
TAPAS~\cite{tapas-asplos25} places VMs, routes requests, and configures
instances to reduce thermal and power peaks, and DualScale~\cite{dualscale}
pairs phase-aware placement with device-level DVFS.
NVIDIA DPS moves power budgets across GPU and rack
groups~\cite{nvidia-dps}, and Power Smoothing damps synchronous workload
power swings~\cite{nvidia-power-smoothing}.
All of these manage workload, device, or cluster power rather than the
split of one GPU's power among its partitions.

\paragraph{GPU multi-tenancy and power interference.}
MISO reconfigures MIG partitions as the job mix
changes~\cite{miso-socc22}, and LithOS schedules work per TPC with
workload-informed device-level DVFS~\cite{lithos-sosp25}.
Both build on the existing GPU interface and can neither meter nor
clock tenants independently.
Recent studies expose the gap.
Schieffer et al.~\cite{schieffer-mig-power} show that seven
co-scheduled training instances trigger device-level throttling on an
H100, so MIG's compute and memory partitioning does not isolate tenants
from the shared cap.
Vamja et al.~\cite{mig-power-partition} estimate per-instance power on
an A100 in software from partition utilization and aggregate GPU power,
and later work attributes job-level energy in shared cloud
GPUs~\cite{untangling-eurosys26}.
We quantify the power-induced latency and throughput loss of
interactive and batch tenants across caps on H100 and B200, and
\sys adds per-partition accounting and per-GPC voltage-frequency
domains in hardware, so that reservations, priorities, and lending
decide how the slowdown is split among MIG tenants.

\section{Conclusion}
\label{sec:conclusion}
We present \sys, a multi-tenant power management architecture that enables software to control power allocation among MIG partitions under a shared device power cap. \sys combines power sensing for GPCs and memory slices with independent per-GPC voltage-frequency domains. Its arbiter uses feed-forward and closed-loop control to allocate power according to per-tenant reservations and priorities, while lending unused budgets to other tenants. Simulation calibrated on H100 and B200 measurements shows that \sys preserves a prioritized latency-critical tenant’s standalone latency across most evaluated caps by directing throttling to its batch neighbor, with protection limited by available power and actuator constraints. These results demonstrate that \sys makes power allocation on spatially shared GPUs an explicit software policy.

\section*{Acknowledgments}
Anthropic's Claude was used
to help edit and improve the text of this paper. The measurements,
the design, and every claim were made and checked by the authors.

\bibliographystyle{ACM-Reference-Format}
\bibliography{references}

@misc{nvidia-wpps,
  title        = {Optimize Data Center Efficiency for {AI} and {HPC} Workloads with Power Profiles},
  author       = {Patel, Pratikkumar and Narayanaswamy, Sreedhar},
  year         = {2025},
  month        = dec,
  howpublished = {NVIDIA Technical Blog, \url{https://developer.nvidia.com/blog/optimize-data-center-efficiency-for-ai-and-hpc-workloads-with-power-profiles/}},
}

@misc{mig-power-partition,
      title={On the Partitioning of GPU Power among Multi-Instances}, 
      author={Tirth Vamja and Kaustabha Ray and Felix George and UmaMaheswari C Devi},
      year={2025},
      eprint={2501.17752},
      archivePrefix={arXiv},
      primaryClass={cs.DC},
      url={https://arxiv.org/abs/2501.17752}, 
}

@inproceedings{untangling-eurosys26,
author = {Jacquet, Pierre and Agusti, Maxime and Caron, Eddy and Coti, Camille and De Assun{\c c}{\~a}o, Marcos Dias and Lef{\`e}vre, Laurent and Orgerie, Anne-C{\'e}cile},
title = {Untangling GPU Power Consumption: Job-Level Inference in Cloud Shared Settings},
year = {2026},
isbn = {9798400722127},
publisher = {Association for Computing Machinery},
address = {New York, NY, USA},
url = {https://doi.org/10.1145/3767295.3769333},
doi = {10.1145/3767295.3769333},
booktitle = {Proceedings of the 21st European Conference on Computer Systems},
pages = {624–640},
numpages = {17},
location = {McEwan Hall/The University of Edinburgh, Edinburgh, Scotland UK},
series = {EUROSYS '26}
}

@inproceedings{ssmdvfs-date25,
  author={Sun, Minqing and Sun, Ruiqi and Shen, Yingtao and Yan, Wei and Hao, Qinfen and Zou, An},
  booktitle={2025 Design, Automation \& Test in Europe Conference (DATE)}, 
  title={SSMDVFS: Microsecond-Scale DVFS on GPGPUs with Supervised and Self-Calibrated ML}, 
  year={2025},
  volume={},
  number={},
  pages={1-7},
  doi={10.23919/DATE64628.2025.10992871}}

@misc{dualscale,
      title={DualScale: Energy-Efficient Disaggregated LLM Serving via Phase-Aware Placement and DVFS}, 
      author={Omar Basit and Yunzhao Liu and Z. Jonny Kong and Y. Charlie Hu},
      year={2026},
      eprint={2602.18755},
      archivePrefix={arXiv},
      primaryClass={cs.DC},
      url={https://arxiv.org/abs/2602.18755}, 
}

@inproceedings{tapas-asplos25,
author = {Stojkovic, Jovan and Zhang, Chaojie and Goiri, {\'I}{\~n}igo and Choukse, Esha and Qiu, Haoran and Fonseca, Rodrigo and Torrellas, Josep and Bianchini, Ricardo},
title = {TAPAS: Thermal- and Power-Aware Scheduling for LLM Inference in Cloud Platforms},
year = {2025},
isbn = {9798400710797},
publisher = {Association for Computing Machinery},
address = {New York, NY, USA},
url = {https://doi.org/10.1145/3676641.3716025},
doi = {10.1145/3676641.3716025},
booktitle = {Proceedings of the 30th ACM International Conference on Architectural Support for Programming Languages and Operating Systems, Volume 2},
pages = {1266–1281},
numpages = {16},
location = {Rotterdam, Netherlands},
series = {ASPLOS '25}
}

@inproceedings{lithos-sosp25,
author = {Coppock, Patrick H. and Zhang, Brian and Solomon, Eliot H. and Kypriotis, Vasilis and Yang, Leon and Sharma, Bikash and Schatzberg, Dan and Mowry, Todd C. and Skarlatos, Dimitrios},
title = {LithOS: An Operating System for Efficient Machine Learning on GPUs},
year = {2025},
isbn = {9798400718700},
publisher = {Association for Computing Machinery},
address = {New York, NY, USA},
url = {https://doi.org/10.1145/3731569.3764818},
doi = {10.1145/3731569.3764818},
booktitle = {Proceedings of the ACM SIGOPS 31st Symposium on Operating Systems Principles},
pages = {1–17},
numpages = {17},
location = {Lotte Hotel World, Seoul, Republic of Korea},
series = {SOSP '25}
}

@misc{schieffer-mig-power,
      title={Taming GPU Underutilization via Static Partitioning and Fine-grained CPU Offloading}, 
      author={Gabin Schieffer and Ruimin Shi and Jie Ren and Ivy Peng},
      year={2026},
      eprint={2604.08451},
      archivePrefix={arXiv},
      primaryClass={cs.DC},
      url={https://arxiv.org/abs/2604.08451}, 
}

@inproceedings{ecosystem-asplos02,
author = {Zeng, Heng and Ellis, Carla S. and Lebeck, Alvin R. and Vahdat, Amin},
title = {ECOSystem: managing energy as a first class operating system resource},
year = {2002},
isbn = {1581135742},
publisher = {Association for Computing Machinery},
address = {New York, NY, USA},
url = {https://doi.org/10.1145/605397.605411},
doi = {10.1145/605397.605411},
booktitle = {Proceedings of the 10th International Conference on Architectural Support for Programming Languages and Operating Systems},
pages = {123–132},
numpages = {10},
location = {San Jose, California},
series = {ASPLOS X}
}

@inproceedings{virtualpower-sosp07,
author = {Nathuji, Ripal and Schwan, Karsten},
title = {VirtualPower: coordinated power management in virtualized enterprise systems},
year = {2007},
isbn = {9781595935915},
publisher = {Association for Computing Machinery},
address = {New York, NY, USA},
url = {https://doi.org/10.1145/1294261.1294287},
doi = {10.1145/1294261.1294287},
booktitle = {Proceedings of Twenty-First ACM SIGOPS Symposium on Operating Systems Principles},
pages = {265–278},
numpages = {14},
location = {Stevenson, Washington, USA},
series = {SOSP '07}
}

@inproceedings{joulemeter-socc10,
author = {Kansal, Aman and Zhao, Feng and Liu, Jie and Kothari, Nupur and Bhattacharya, Arka A.},
title = {Virtual machine power metering and provisioning},
year = {2010},
isbn = {9781450300360},
publisher = {Association for Computing Machinery},
address = {New York, NY, USA},
url = {https://doi.org/10.1145/1807128.1807136},
doi = {10.1145/1807128.1807136},
booktitle = {Proceedings of the 1st ACM Symposium on Cloud Computing},
pages = {39–50},
numpages = {12},
location = {Indianapolis, Indiana, USA},
series = {SoCC '10}
}

@inproceedings{powercontainers-asplos13,
author = {Shen, Kai and Shriraman, Arrvindh and Dwarkadas, Sandhya and Zhang, Xiao and Chen, Zhuan},
title = {Power containers: an OS facility for fine-grained power and energy management on multicore servers},
year = {2013},
isbn = {9781450318709},
publisher = {Association for Computing Machinery},
address = {New York, NY, USA},
url = {https://doi.org/10.1145/2451116.2451124},
doi = {10.1145/2451116.2451124},
booktitle = {Proceedings of the Eighteenth International Conference on Architectural Support for Programming Languages and Operating Systems},
pages = {65–76},
numpages = {12},
location = {Houston, Texas, USA},
series = {ASPLOS '13}
}

@misc{routerwise,
      title={RouterWise: Joint Resource Allocation and Routing for Latency-Aware Multi-Model LLM Serving}, 
      author={Hossein Hosseini Kasnavieh and Gholamreza Haffari and Christopher Leckie and Adel N. Toosi},
      year={2026},
      eprint={2604.10907},
      archivePrefix={arXiv},
      primaryClass={cs.NI},
      url={https://arxiv.org/abs/2604.10907}, 
}

@inproceedings{flexllm,
author = {Oliaro, Gabriele and Miao, Xupeng and Cheng, Xinhao and Kada, Vineeth and Wu, Mengdi and Gao, Ruohan and Huang, Yingyi and Delacourt, Remi and Yang, April and Wang, Yingcheng and Unger, Colin and Jia, Zhihao},
title = {FlexLLM: token-level co-serving of LLM inference and finetuning with SLO guarantees},
year = {2026},
isbn = {978-1-939133-54-0},
publisher = {USENIX Association},
address = {USA},
booktitle = {Proceedings of the 23rd USENIX Symposium on Networked Systems Design and Implementation},
articleno = {73},
numpages = {21},
location = {Renton, WA, USA},
series = {NSDI '26}
}

@misc{c2cserve,
      title={C2CServe: Leveraging NVLink-C2C for Elastic Serverless LLM Serving on MIG}, 
      author={Shutian Luo and Ali Zafar Sadiq and Rui Yang and Mingye Zhang and Haiying Shen and Wei Wang and Yue Cheng},
      year={2026},
      eprint={2605.19481},
      archivePrefix={arXiv},
      primaryClass={cs.OS},
      url={https://arxiv.org/abs/2605.19481}, 
}

@inproceedings{reef-osdi22,
author = {Mingcong Han and Hanze Zhang and Rong Chen and Haibo Chen},
title = {Microsecond-scale Preemption for Concurrent {GPU-accelerated} {DNN} Inferences},
booktitle = {16th USENIX Symposium on Operating Systems Design and Implementation (OSDI 22)},
year = {2022},
isbn = {978-1-939133-28-1},
address = {Carlsbad, CA},
pages = {539--558},
url = {https://www.usenix.org/conference/osdi22/presentation/han},
publisher = {USENIX Association},
month = jul
}

@misc{nvidia-mps,
  title        = {Multi-Process Service},
  author       = {{NVIDIA Corporation}},
  year         = {2026},
  howpublished = {\url{https://docs.nvidia.com/deploy/mps/latest/index.html}},
}

@misc{nvidia-mig,
  title        = {{NVIDIA} Multi-Instance {GPU} User Guide},
  author       = {{NVIDIA Corporation}},
  year         = {2026},
  howpublished = {\url{https://docs.nvidia.com/datacenter/tesla/mig-user-guide/}},
}

@misc{nvidia-wpp-arxiv,
      title={Datacenter Energy Optimized Power Profiles}, 
      author={Sreedhar Narayanaswamy and Pratikkumar Dilipkumar Patel and Ian Karlin and Apoorv Gupta and Sudhir Saripalli and Janey Guo},
      year={2025},
      eprint={2510.03872},
      archivePrefix={arXiv},
      primaryClass={cs.DC},
      url={https://arxiv.org/abs/2510.03872}, 
}

@misc{intel-sstcp,
  title        = {Intel Speed Select Technology --- Core Power ({Intel} {SST-CP}) Overview Technology Guide},
  author       = {{Intel Corporation}},
  year         = {2023},
  month        = mar,
  howpublished = {\url{https://www.intel.com/content/www/us/en/content-details/638103/intel-speed-select-technology-core-power-intel-sst-cp-overview-technology-guide.html}},
}

@inproceedings{peres-ospert13,
  title={Reverse engineering power management on NVIDIA GPUs-Anatomy of an autonomic-ready system},
  author={Peres, Martin},
  booktitle={ECRTS, Operating Systems Platforms for Embedded Real-Time applications 2013},
  year={2013}
}

@misc{gtx680-whitepaper,
  title        = {{NVIDIA} {GeForce} {GTX} 680: The Fastest, Most Efficient {GPU} Ever Built},
  author       = {{NVIDIA Corporation}},
  year         = {2012},
  month        = mar,
  howpublished = {\url{https://www.nvidia.com/content/pdf/product-specifications/geforce_gtx_680_whitepaper_final.pdf}},
}

@inproceedings{builtin-sensor-sc24,
author = {Yang, Zeyu and Adamek, Karel and Armour, Wesley},
title = {Accurate and Convenient Energy Measurements for GPUs: A Detailed Study of NVIDIA GPU's Built-In Power Sensor},
year = {2024},
isbn = {9798350352917},
publisher = {IEEE Press},
url = {https://doi.org/10.1109/SC41406.2024.00028},
doi = {10.1109/SC41406.2024.00028},
booktitle = {Proceedings of the International Conference for High Performance Computing, Networking, Storage, and Analysis},
articleno = {22},
numpages = {17},
location = {Atlanta, GA, USA},
series = {SC '24}
}

@inproceedings{polca-asplos24,
author = {Patel, Pratyush and Choukse, Esha and Zhang, Chaojie and Goiri, {\'I}{\~n}igo and Warrier, Brijesh and Mahalingam, Nithish and Bianchini, Ricardo},
title = {Characterizing Power Management Opportunities for LLMs in the Cloud},
year = {2024},
isbn = {9798400703867},
publisher = {Association for Computing Machinery},
address = {New York, NY, USA},
url = {https://doi.org/10.1145/3620666.3651329},
doi = {10.1145/3620666.3651329},
booktitle = {Proceedings of the 29th ACM International Conference on Architectural Support for Programming Languages and Operating Systems, Volume 3},
pages = {207–222},
numpages = {16},
location = {La Jolla, CA, USA},
series = {ASPLOS '24}
}

@inproceedings{supercloud-capping-socc23,
author = {Zhao, Dan and Samsi, Siddharth and McDonald, Joseph and Li, Baolin and Bestor, David and Jones, Michael and Tiwari, Devesh and Gadepally, Vijay},
title = {Sustainable Supercomputing for AI: GPU Power Capping at HPC Scale},
year = {2023},
isbn = {9798400703874},
publisher = {Association for Computing Machinery},
address = {New York, NY, USA},
url = {https://doi.org/10.1145/3620678.3624793},
doi = {10.1145/3620678.3624793},
booktitle = {Proceedings of the 2023 ACM Symposium on Cloud Computing},
pages = {588–596},
numpages = {9},
location = {Santa Cruz, CA, USA},
series = {SoCC '23}
}

@inproceedings{dynamollm-hpca25,
  author={Stojkovic, Jovan and Zhang, Chaojie and Goiri, Íñigo and Torrellas, Josep and Choukse, Esha},
  booktitle={2025 IEEE International Symposium on High Performance Computer Architecture (HPCA)}, 
  title={DynamoLLM: Designing LLM Inference Clusters for Performance and Energy Efficiency}, 
  year={2025},
  volume={},
  number={},
  pages={1348-1362},
  doi={10.1109/HPCA61900.2025.00102}}

@inproceedings{throttllem-hpca25,
  author={Kakolyris, Andreas Kosmas and Masouros, Dimosthenis and Vavaroutsos, Petros and Xydis, Sotirios and Soudris, Dimitrios},
  booktitle={2025 IEEE International Symposium on High Performance Computer Architecture (HPCA)}, 
  title={throttLL’eM: Predictive GPU Throttling for Energy Efficient LLM Inference Serving}, 
  year={2025},
  volume={},
  number={},
  pages={1363-1378},
  doi={10.1109/HPCA61900.2025.00103}}

@inproceedings{gpucapp-hipc18,
  author={Straube, Kramer and Lowe-Power, Jason and Nitta, Christopher and Farrens, Matthew and Akella, Venkatesh},
  booktitle={2018 IEEE 25th International Conference on High Performance Computing (HiPC)}, 
  title={Improving Provisioned Power Efficiency in HPC Systems with GPU-CAPP}, 
  year={2018},
  volume={},
  number={},
  pages={112-122},
  doi={10.1109/HiPC.2018.00021}}

@inproceedings{regate-micro25,
author = {Xue, Yuqi and Huang, Jian},
title = {ReGate: Enabling Power Gating in Neural Processing Units},
year = {2025},
isbn = {9798400715730},
publisher = {Association for Computing Machinery},
address = {New York, NY, USA},
url = {https://doi.org/10.1145/3725843.3756038},
doi = {10.1145/3725843.3756038},
booktitle = {Proceedings of the 58th IEEE/ACM International Symposium on Microarchitecture},
pages = {1160–1177},
numpages = {18},
location = {
},
series = {MICRO '25}
}

@inproceedings{rapl-islped10,
  author={David, Howard and Gorbatov, Eugene and Hanebutte, Ulf R. and Khanna, Rahul and Le, Christian},
  booktitle={2010 ACM/IEEE International Symposium on Low-Power Electronics and Design (ISLPED)}, 
  title={RAPL: Memory power estimation and capping}, 
  year={2010},
  volume={},
  number={},
  pages={189-194},
  doi={10.1145/1840845.1840883}}

@inproceedings{pcstall-asplos23,
author = {Bharadwaj, Srikant and Das, Shomit and Mazumdar, Kaushik and Beckmann, Bradford M. and Kosonocky, Stephen},
title = {Predict; Don't React for Enabling Efficient Fine-Grain DVFS in GPUs},
year = {2024},
isbn = {9798400703942},
publisher = {Association for Computing Machinery},
address = {New York, NY, USA},
url = {https://doi.org/10.1145/3623278.3624756},
doi = {10.1145/3623278.3624756},
booktitle = {Proceedings of the 28th ACM International Conference on Architectural Support for Programming Languages and Operating Systems, Volume 4},
pages = {253–267},
numpages = {15},
location = {Vancouver, BC, Canada},
series = {ASPLOS '23}
}

@inproceedings{vllm-sosp23,
author = {Kwon, Woosuk and Li, Zhuohan and Zhuang, Siyuan and Sheng, Ying and Zheng, Lianmin and Yu, Cody Hao and Gonzalez, Joseph and Zhang, Hao and Stoica, Ion},
title = {Efficient Memory Management for Large Language Model Serving with PagedAttention},
year = {2023},
isbn = {9798400702297},
publisher = {Association for Computing Machinery},
address = {New York, NY, USA},
url = {https://doi.org/10.1145/3600006.3613165},
doi = {10.1145/3600006.3613165},
booktitle = {Proceedings of the 29th Symposium on Operating Systems Principles},
pages = {611–626},
numpages = {16},
location = {Koblenz, Germany},
series = {SOSP '23}
}

@article{mittal-dvfs-survey,
author = {Mittal, Sparsh and Vetter, Jeffrey S.},
title = {A Survey of Methods for Analyzing and Improving GPU Energy Efficiency},
year = {2014},
issue_date = {January 2015},
publisher = {Association for Computing Machinery},
address = {New York, NY, USA},
volume = {47},
number = {2},
issn = {0360-0300},
url = {https://doi.org/10.1145/2636342},
doi = {10.1145/2636342},
journal = {ACM Comput. Surv.},
month = aug,
articleno = {19},
numpages = {23},
}

@inproceedings{thunderbolt-osdi20,
author = {Li, Shaohong and Wang, Xi and Zhang, Xiao and Kontorinis, Vasileios and Kodakara, Sreekumar and Lo, David and Ranganathan, Parthasarathy},
title = {Thunderbolt: throughput-optimized, quality-of-service-aware power capping at scale},
year = {2020},
isbn = {978-1-939133-19-9},
publisher = {USENIX Association},
address = {USA},
booktitle = {Proceedings of the 14th USENIX Conference on Operating Systems Design and Implementation},
articleno = {70},
numpages = {15},
series = {OSDI'20}
}

@inproceedings{dynamo-isca16,
author = {Wu, Qiang and Deng, Qingyuan and Ganesh, Lakshmi and Hsu, Chang-Hong and Jin, Yun and Kumar, Sanjeev and Li, Bin and Meza, Justin and Song, Yee Jiun},
title = {Dynamo: facebook's data center-wide power management system},
year = {2016},
isbn = {9781467389471},
publisher = {IEEE Press},
url = {https://doi.org/10.1109/ISCA.2016.48},
doi = {10.1109/ISCA.2016.48},
booktitle = {Proceedings of the 43rd International Symposium on Computer Architecture},
pages = {469–480},
numpages = {12},
location = {Seoul, Republic of Korea},
series = {ISCA '16}
}

@inproceedings{miso-socc22,
author = {Li, Baolin and Patel, Tirthak and Samsi, Siddharth and Gadepally, Vijay and Tiwari, Devesh},
title = {MISO: exploiting multi-instance GPU capability on multi-tenant GPU clusters},
year = {2022},
isbn = {9781450394147},
publisher = {Association for Computing Machinery},
address = {New York, NY, USA},
url = {https://doi.org/10.1145/3542929.3563510},
doi = {10.1145/3542929.3563510},
booktitle = {Proceedings of the 13th Symposium on Cloud Computing},
pages = {173–189},
numpages = {17},
location = {San Francisco, California},
series = {SoCC '22}
}

@inproceedings{frontier-powercap-sc25,
author = {Costa, Mariana Toledo and Georgiadou, Antigoni and White, James B. and Alvarez, Bruno Villasenor and Polo, Jord{\`a} and Shin, Woong and Navaux, Philippe Olivier Alexandre and Messer, Bronson and Lorenzon, Arthur Francisco},
title = {Characterizing the Impact of GPU Power Management on an Exascale System},
year = {2025},
isbn = {9798400718717},
publisher = {Association for Computing Machinery},
address = {New York, NY, USA},
url = {https://doi.org/10.1145/3731599.3767702},
doi = {10.1145/3731599.3767702},
booktitle = {Proceedings of the SC '25 Workshops of the International Conference for High Performance Computing, Networking, Storage and Analysis},
pages = {1524–1533},
numpages = {10},
location = {
},
series = {SC Workshops '25}
}

@misc{nvidia-smi-manual,
  author       = {{NVIDIA Corporation}},
  title        = {{nvidia-smi}: {NVIDIA} System Management Interface Program},
  howpublished = {\url{https://docs.nvidia.com/deploy/nvidia-smi/}},
  year         = {2026},
}

@inproceedings{lu-odps-isscc25,
  author={Lu, Chien-Yu and Huang, Bo-Jr and Chen, Min-Chieh and Tsai, Alfred and Fang, Eric Jia-Wei and Cho, Yuju and Liu, Rex Che-Yuan and Wang, Ericbill and Tsao, You-Ming and Mair, Hugh and Hwang, Shih-Arn},
  booktitle={2025 IEEE International Solid-State Circuits Conference (ISSCC)}, 
  title={Run-Time Power Management System by on-Die Power Sensor with Silicon Machine Learning-Based Calibration in a 3nm Octa-Core CPU}, 
  year={2025},
  volume={68},
  number={},
  pages={160-162},
  doi={10.1109/ISSCC49661.2025.10904564}}

@misc{ibm-pg-current-patent,
  author       = {Miguel E. Perez and Michael Sperling and Michael Floyd and John Francis Bulzacchelli},
  title        = {Current measurement in power-gated microprocessors},
  howpublished = {U.S. Patent 11,435,426, International Business Machines Corp.},
  year         = {2022},
  url          = {https://patents.google.com/patent/US11435426B2/en}
}

@misc{intel-current-sensor-patent,
  author       = {Ramnarayanan Muthukaruppan and Srinivasulu Malepati and Atul Kumar and Santhosh Nene},
  title        = {Low power current sensor},
  howpublished = {U.S. Patent 9,638,720, Intel Corp.},
  year         = {2017},
  url = {https://patents.google.com/patent/US9638720}
}

@article{karimpour-didc24,
AUTHOR = {Karimpour, Saeid and Sekyere, Michael and Bruce, Isaac and Darko, Emmanuel Nti and Chen, Degang and McAndrew, Colin C. and Garrity, Doug and Jin, Xiankun and Hatirnaz, Ilhan and He, Chen},
TITLE = {Direct Current to Digital Converter (DIDC): A Current Sensor},
JOURNAL = {Sensors},
VOLUME = {24},
YEAR = {2024},
NUMBER = {21},
ARTICLE-NUMBER = {6789},
URL = {https://www.mdpi.com/1424-8220/24/21/6789},
PubMedID = {39517686},
ISSN = {1424-8220},
DOI = {10.3390/s24216789}
}

@misc{jetson-orin-guide,
  author       = {{NVIDIA}},
  title        = {Jetson {Linux} Developer Guide: Platform Power and Performance, Jetson {Orin} Series (TPC power gating, \texttt{tpc\_pg\_mask})},
  howpublished = {\url{https://docs.nvidia.com/jetson/archives/r35.4.1/DeveloperGuide/text/SD/PlatformPowerAndPerformance/JetsonOrinNanoSeriesJetsonOrinNxSeriesAndJetsonAgxOrinSeries.html}},
  year         = {2023},
}

@inproceedings{vidur-mlsys24,
 author = {Agrawal, Amey and Kedia, Nitin and Mohan, Jayashree and Panwar, Ashish and Kwatra, Nipun and Gulavani, Bhargav S. and Ramjee, Ramachandran and Tumanov, Alexey},
 booktitle = {Proceedings of Machine Learning and Systems},
 editor = {P. Gibbons and G. Pekhimenko and C. De Sa},
 pages = {351--366},
 title = {VIDUR: A LARGE-SCALE SIMULATION FRAMEWORK FOR LLM INFERENCE},
 url = {https://proceedings.mlsys.org/paper_files/paper/2024/file/b74a8de47d2b3c928360e0a011f48351-Paper-Conference.pdf},
 volume = {6},
 year = {2024}
}

@inproceedings{xue-enpu-micro26,
      title={Enabling Spatially Fine-Grained DVFS in Neural Processing Units for Energy-Efficient LLM Serving}, 
      author={Yuqi Xue and Jerry Wu and Corey Yu and Jian Huang},
      year={2026},
      eprint={2607.16473},
      archivePrefix={arXiv},
      primaryClass={cs.AR},
      url={https://arxiv.org/abs/2607.16473}, 
}

@inproceedings{iced-micro24,
author = {Tan, Cheng and Jiang, Miaomiao and Patil, Deepak and Ou, Yanghui and Li, Zhaoying and Ju, Lei and Mitra, Tulika and Park, Hyunchul and Tumeo, Antonino and Zhang, Jeff},
title = {ICED: An Integrated CGRA Framework Enabling DVFS-Aware Acceleration},
year = {2024},
publisher = {IEEE Press},
url = {https://doi.org/10.1109/MICRO61859.2024.00099},
doi = {10.1109/MICRO61859.2024.00099},
booktitle = {Proceedings of the 2024 57th IEEE/ACM International Symposium on Microarchitecture},
pages = {1338–1352},
numpages = {15},
location = {Austin, TX, USA},
series = {MICRO '24}
}

@inproceedings{gomes-ponte-vecchio-isscc22,
  author = {Wilfred Gomes and Altug Koker and Pat Stover and Doug Ingerly and Scott Siers and Srikrishnan Venkataraman and Chris Pelto and Tejas Shah and Amreesh Rao and Frank O'Mahony and Eric Karl and Lance Cheney and Iqbal Rajwani and Hemant Jain and Ryan Cortez and Arun Chandrasekhar and Basavaraj Kanthi and Raja Koduri},
  title = {{Ponte Vecchio}: A Multi-Tile {3D} Stacked Processor for Exascale Computing},
  booktitle = {2022 IEEE International Solid-State Circuits Conference (ISSCC)},
  year = {2022},
  pages = {42--44},
  publisher = {IEEE},
  doi = {10.1109/ISSCC42614.2022.9731673},
  note = {\href{https://www.hpcuserforum.com/wp-content/uploads/2021/05/Gomes_Intel_Ponte-Vecchio_Mar2022-HPC-UF.pdf\#page=29}{Intel presentation, slides 29--30}}
}

@article{kim-fivr-jssc16,
  author={Kim, Stephen T. and Shih, Yi-Chun and Mazumdar, Kaushik and Jain, Rinkle and Ryan, Joseph F. and Tokunaga, Carlos and Augustine, Charles and Kulkarni, Jaydeep P. and Ravichandran, Krishnan and Tschanz, James W. and Khellah, Muhammad M. and De, Vivek},
  journal={IEEE Journal of Solid-State Circuits}, 
  title={Enabling Wide Autonomous DVFS in a 22 nm Graphics Execution Core Using a Digitally Controlled Fully Integrated Voltage Regulator}, 
  year={2016},
  volume={51},
  number={1},
  pages={18-30},
  doi={10.1109/JSSC.2015.2457920}}

@misc{nvidia-h100-pcie-pb,
  title = {{NVIDIA H100 PCIe GPU} Product Brief, {PB-11133-001\_v02}},
  author = {{NVIDIA}},
  year = {2022},
  month = nov,
  howpublished = {\url{https://www.nvidia.com/content/dam/en-zz/Solutions/gtcs22/data-center/h100/PB-11133-001_v01.pdf}},
}

@misc{nvidia-h100-nvl-pb,
  title = {{NVIDIA H100 NVL GPU} Product Brief, {PB-11773-001\_v01}},
  author = {{NVIDIA}},
  year = {2024},
  month = mar,
  howpublished = {\url{https://www.nvidia.com/content/dam/en-zz/Solutions/Data-Center/h100/PB-11773-001_v01.pdf}},
}

@misc{lenovo-hgx-b200,
  title = {{ThinkSystem NVIDIA HGX B200 180GB 1000W GPU} Product Guide},
  author = {{Lenovo Press}},
  year = {2026},
  month = jan,
  howpublished = {\url{https://lenovopress.lenovo.com/lp2226-thinksystem-nvidia-b200-180gb-1000w-gpu}},
}

@misc{semianalysis-blackwell,
  title        = {{Nvidia Blackwell} Perf {TCO} Analysis -- {B100} vs {B200} vs {GB200NVL72}},
  author       = {Dylan Patel and Daniel Nishball},
  year         = {2024},
  month        = apr,
  day          = {10},
  howpublished = {SemiAnalysis, \url{https://newsletter.semianalysis.com/p/nvidia-blackwell-perf-tco-analysis}},
  urldate      = {2026-09-08},
}

@inproceedings{hotpixels-sec23,
author = {Taneja, Hritvik and Kim, Jason and Xu, Jie Jeff and Van Schaik, Stephan and Genkin, Daniel and Yarom, Yuval},
title = {Hot pixels: frequency, power, and temperature attacks on GPUs and arm SoCs},
year = {2023},
isbn = {978-1-939133-37-3},
publisher = {USENIX Association},
address = {USA},
booktitle = {Proceedings of the 32nd USENIX Conference on Security Symposium},
articleno = {351},
numpages = {18},
location = {Anaheim, CA, USA},
series = {SEC '23}
}

@inproceedings{input-dependent-power,
author = {Gregersen, Theo and Patel, Pratyush and Choukse, Esha},
title = {Input-Dependent Power Usage in GPUs},
year = {2025},
isbn = {9798350355543},
publisher = {IEEE Press},
url = {https://doi.org/10.1109/SCW63240.2024.00235},
doi = {10.1109/SCW63240.2024.00235},
booktitle = {Proceedings of the SC '24 Workshops of the International Conference on High Performance Computing, Network, Storage, and Analysis},
pages = {1872–1877},
numpages = {6},
location = {Atlanta, GA, USA},
series = {SC-W '24}
}

@techreport{h100-whitepaper,
  author      = {{NVIDIA Corporation}},
  title       = {{NVIDIA H100 Tensor Core GPU Architecture}},
  institution = {NVIDIA Corporation},
  type        = {Whitepaper},
  number      = {v1.04},
  year        = {2023},
  month       = may,
  url         = {https://resources.nvidia.com/en-us-hopper-architecture/nvidia-h100-tensor-c},
}

@misc{nvidia-dps,
  title        = {{NVIDIA} Dynamic Power Software ({DPS}) Documentation, Version 0.8},
  author       = {{NVIDIA Corporation}},
  year         = {2026},
  howpublished = {\url{https://docs.nvidia.com/datacenter/dps/versions/0.8/}},
}

@misc{nvidia-power-smoothing,
  title        = {How New {GB300} {NVL72} Features Provide Steady Power for {AI}},
  author       = {Dimitrov, Rouslan and Petty, Harry and Srivastava, Neeraj and Blake, Mathias},
  year         = {2025},
  month        = jul,
  howpublished = {NVIDIA Technical Blog, \url{https://developer.nvidia.com/blog/how-new-gb300-nvl72-features-provide-steady-power-for-ai/}},
}

@misc{ibex-lowrisc,
  author       = {{lowRISC}},
  title        = {An Update on {Ibex}, Our Microcontroller-Class {CPU} Core},
  year         = {2019},
  howpublished = {\url{https://lowrisc.org/news/an-update-on-ibex-our-microcontroller-class-cpu-core/}},
}

@inproceedings{cochet-asscc16,
  author    = {Martin Cochet and Alberto Puggelli and Ben Keller and Brian Zimmer and Milovan Blagojevic and Sylvain Clerc and Philippe Roche and Jean-Luc Autran and Borivoje Nikoli{\'c}},
  title     = {On-chip supply power measurement and waveform reconstruction in a 28nm {FD-SOI} processor {SoC}},
  booktitle = {IEEE Asian Solid-State Circuits Conference (A-SSCC)},
  year      = {2016},
  doi       = {10.1109/ASSCC.2016.7844151}
}

\end{document}